\documentclass[lettersize,journal]{IEEEtran}
\usepackage{amsmath,amsfonts}
\usepackage[acronym]{glossaries}
\usepackage{algorithm}
\usepackage{algpseudocode}
\usepackage{bm}
\usepackage{array}
\usepackage[caption=false,font=footnotesize,labelfont=rm,textfont=rm]{subfig}
\usepackage{textcomp}
\usepackage{stfloats}
\usepackage{tabularx}
\usepackage{url}
\usepackage{overpic}
\usepackage{verbatim}
\usepackage{graphicx}
\usepackage{tikz}
\usetikzlibrary{arrows.meta}
\usepackage{grffile}
\usepackage{xcolor}
\usepackage[noadjust]{cite} 
\usepackage[colorlinks=true, allcolors=blue]{hyperref}
\newacronym{dd}{DD}{delay-Doppler}
\newacronym{otfs}{OTFS}{orthogonal time frequency space}
\newacronym{idft}{IDFT}{inverse discrete Fourier transform}
\newacronym{dft}{DFT}{discrete Fourier transform}
\newacronym{dt}{DT}{delay-time}
\newacronym{cp}{CP}{cyclic prefix}

\newacronym{2d}{2D}{two dimensional}
\newacronym{dtft}{DTFT}{discrete time Fourier transform}
\newacronym{tf}{TF}{time-frequency}
\newacronym{esprit}{ESPRIT}{estimation of signal parameters via rotational invariance techniques}
\newacronym{los}{LoS}{line of sight}
\newacronym{nlos}{NLoS}{non line of sight}
\newacronym{isfft}{ISFFT}{inverse symplectic finite Fourier transform}
\newacronym{sfft}{SFFT}{symplectic finite Fourier transform}
\newacronym{fft}{FFT}{fast Fourier transform}
\newacronym{ifft}{IFFT}{inverse fast Fourier transform}
\newacronym{1g}{1G}{first generation}
\newacronym{4g}{4G}{fourth generation}
\newacronym{5g}{5G}{fifth generation}
\newacronym{6g}{6G}{sixth generation}
\newacronym{ckm}{CKM}{channel knowledge map}
\newacronym{aod}{AoD}{angle of departure}
\newacronym{mse}{MSE}{mean square error}
\newacronym{ep}{EP}{embedded pilot}
\newacronym{bs}{BS}{base station}
\newacronym{fl}{FL}{federated learning}
\newacronym{cds}{CDS}{cyclic difference set}
\newacronym{csi}{CSI}{channel state information}
\newacronym{uav}{UAV}{unmanned aerial vehicle}
\newacronym{mmimo}{mMIMO}{massive multiple-input multiple-output}
\newacronym{mmwave}{mmWave}{millimeter-wave}
\newacronym{ofdm}{OFDM}{orthogonal frequency-division multiplexing}
\newacronym{imi}{IMI}{identical multi-set intersection}
\newacronym{isi}{ISI}{inter-symbol interference}
\newacronym{cs}{CS}{compressed sensing}
\newacronym{siso}{SISO}{single-input-single-output}
\newacronym{iai}{IAI}{inter-antenna interference}
\newacronym{ici}{ICI}{inter-carrier interference}
\newacronym{rf}{RF}{radio frequency}
\newacronym{fr2}{FR2}{frequency range 2}
\newacronym{fr1}{FR1}{frequency range 1}
\newacronym{3gpp}{3GPP}{3rd Generation Partnership Project}
\newacronym{ompfr}{OMPFR}{orthogonal matching pursuit with fractional
	refinement}
\newacronym{ss}{SS}{spatially spread}
\newacronym{doa}{DoA}{direction of arrival}
\newacronym{dda}{DDA}{delay, Doppler, and angular}
\newacronym{3d}{3D}{three dimensional}
\newacronym{pgm}{PGM}{proximal gradient descent}
\newacronym{ls}{LS}{least squares}
\newacronym{lms}{LMS}{least mean square}
\newacronym{kf}{KF}{Kalman filter}
\newacronym{ekf}{EKF}{extended Kalman filter}
\newacronym{bem}{BEM}{basis expansion model}
\newacronym{ser}{SER}{symbols error rate}
\newacronym{ukf}{UKF}{unscented Kalman filter}
\newacronym{crlb}{CRLB}{Cramer-Rao lower bound}
\newacronym{vkf}{VKF}{vector Kalman filter}
\newacronym{scm}{SCM}{spatial
	channel model}
\newacronym{cir}{CIR}{channel impulse response}
\newacronym{satc}{SATC}{spatial average of temporal correlation}
\newacronym{ar}{AR}{autoregressive}
\newacronym{mlp}{MLP}{multi-layer perceptron}
\newacronym{lmmse}{LMMSE}{linear minimum mean square error}
\newacronym{gdss}{GDSS}{gabor division spread spectrum}
\newacronym{rmse}{RMSE}{root mean square error}
\newacronym{zblp}{ZBLP}{zero-bin low-PAPR}
\newacronym{papr}{PAPR}{peak-to-average-power ratio}
\newacronym{zpotfs}{ZP-OTFS}{zero-pad OTFS}
\newacronym{rv}{RV}{range-velocity}
\newacronym{ftst}{FTST}{fast-time-slow-time}

\newacronym{idi}{IDI}{inter-Doppler interference}
\newacronym{iddi}{IDDI}{inter-delay-Doppler interference}
\newacronym{vrcf}{VRCF}{variable resolution coarse-to-fine}
\newacronym{isac}{ISAC}{integrated sensing and communication}
\newacronym{mlmfs}{ML-MFS}{maximum likelihood based on multi-frame superposition}
\newacronym{woamfs}{WOA-MFS}{whale optimization multi-frame superposition}
\newacronym{ml}{ML}{maximum likelihood}
\newacronym{am}{A\&M}{Aboutanios and Mulgrew}
\newacronym{haqse}{HAQSE}{hybrid A\&M and q-shift estimator}
\newacronym{cfh}{CFH}{coarse-to-fine HAQSE}
\newacronym{music}{MUSIC}{Multiple Signal Classification}
\newacronym{snr}{SNR}{signal-to-noise ratio}
\newacronym{oddm}{ODDM}{orthogonal delay-Doppler division Multiplexing}
\newacronym{sbl}{SBL}{sparse Bayesian learning}
\newacronym{grasbi}{GRASBI}{grid refinement and adjustment-based sparse Bayesian inference}
\newacronym{tgraesbi}{T-GRAESBI}{grid refinement and adjustment-based sparse Bayesian inference with Student's t distribution}
\newacronym{ogsbi}{OGSBI}{off-grid sparse Bayesian inference}

\newacronym{gesbi}{GESBI}{grid evolution-based sparse Bayesian inference}
\newacronym{tgeesbi}{T-GEESBI}{grid evolution-based efficient sparse Bayesian inference with Student's t distribution}
\newacronym{1d}{1D}{one-dimensional}
\newacronym{qse}{QSE}{$q$-shift estimator}
\newacronym{mqse}{mQSE}{modified 
	\gls{qse}}
\newacronym{io}{I/O}{input-output}

\newacronym{omp}{OMP}{orthogonal matching pursuit}
\newacronym{somp}{SOMP}{structured OMP}
\newacronym{kd}{$K$D}{$K$-dimensional}
\newacronym{embb}{eMBB}{enhanced mobile broadband}
\newacronym{urllc}{URLLC}{ultra-reliable low-latency communications}
\newacronym{mmtc}{mMTC}{massive machine-type communications}

\newacronym{fembb}{feMBB}{further enhanced mobile broadband}
\newacronym{eurllc}{eURLLC}{enhanced ultra-reliable low-latency communications}
\newacronym{ummtc}{umMTC}{ultra-massive machine-type communications}
\newacronym{mimo}{MIMO}{multiple-input multiple-output}

\newacronym{ldhmc}{LDHMC}{long-distance and high-mobility communications}
\newacronym{elpc}{eLPC}{enhanced low-power communications}

\newacronym{tdma}{TDMA}{time division multiple access}
\newacronym{fdma}{FDMA}{frequency division multiple access}
\newacronym{cdma}{CDMA}{code division multiple access}

\newacronym{ber}{BER}{bit error rate}
\newacronym{awgn}{AWGN}{additive white Gaussian noise}
\newacronym{ma}{MA}{multiple access}
\newacronym{2g}{2G}{second generation}
\newacronym{3g}{3G}{third generation}
\newacronym{sms}{SMS}{short message service}
\newacronym{ofdma}{OFDMA}{orthogonal frequency division multiple access}
\newacronym{scfdma}{SC-FDMA}{single-carrier frequency division multiple access}
\newacronym{fbmc}{FBMC}{filter bank multicarrier}
\newacronym{oob}{OOB}{out-of-band}
\newacronym{fofdm}{f-OFDM}{filtered OFDM}
\newacronym{oma}{OMA}{orthogonal multiple access}
\newacronym{noma}{NOMA}{non-orthogonal multiple access}
\newacronym{qam}{QAM}{quadrature amplitude modulation}
\newacronym{dmt}{DMT}{discrete  multitone}
\newacronym{mu}{MU}{multi-user}
\newacronym{bd}{BD}{block diagonalization}
\newacronym{zak}{ZAK}{Zak}
\newacronym{dzt}{DZT}{discrete Zak transform}
\newacronym{idzt}{IDZT}{inverse discrete Zak transform}
\newacronym{rcpotfs}{RCP-OTFS}{reduced cyclic-prefix OTFS}
\newacronym{rzpotfs}{RZP-OTFS}{reduced zero-pad OTFS}
\newacronym{cpotfs}{CP-OTFS}{cyclic-prefix OTFS}
\newacronym{dtzt}{DTZT}{discrete time Zak transform}
\newacronym{fde}{FDE}{frequency domain equalization}
\newacronym{mrc}{MRC}{maximum ratio combining}
\newacronym{map}{MAP}{maximum a posteriori}
\newacronym{zf}{ZF}{zero forcing}
\newacronym{zdf}{ZC}{Zadoff-Chu}
\newacronym{gsvd}{GSVD}{generalized singular value decomposition}
\newacronym{dfe}{DFE}{decision feedback equalizer}
\newacronym{mp}{MP}{message passing}
\newacronym{oamp}{OAMP}{orthogonal approximate message passing}
\newacronym{gmp}{GMP}{gaussian message passing}
\newacronym{pcp}{PCP}{pilot with CP}
\newacronym{mamp}{MAMP}{memory approximate message passing}
\newacronym{nmse}{NMSE}{normalized mean square error}
\newacronym{las}{LAS}{likelihood ascent search}
\newacronym{mmse}{MMSE}{minimum mean square error}
\newacronym{sip}{SIP}{superimposed pilot}
\newacronym{sp}{SP}{spreaded pilot}
\newacronym{ldpc}{LDPC}{low-density parity-check}
\newacronym{epicce}{EPICCE}{message passing (expectation propagation)-based interference canceling channel estimation}
\newacronym{ul}{UL}{uplink}
\newacronym{dl}{DL}{downlink}
\newacronym{vbl-somp}{VBL-SOMP}{variable block length-simultaneous orthogonal matching pursuit}
\newacronym{sbee}{SBEE}{smoothed basis expansion extrapolation}
\newacronym{v2i}{V2I}{vehicle-to-infrastructure}
\newacronym{rsu}{RSU}{ roadside unit}
\newacronym{ula}{ULAs}{uniform linear arrays}
\newacronym{sdr}{SDR}{software-defined radio}
\newacronym{zc}{ZC}{Zadoff–Chu}
\newacronym{sinr}{SINR}{signal-to-interference-plus-noise ratio}
\newacronym{egc}{EGC}{equal gain combining}
\newacronym{ccdf}{CCDF}{complementary cumulative distribution function}
\newacronym{p2cp}{P2CP}{pilot with two-dimensional cyclic prefix }
\newacronym{fam}{FAM}{frequency-domain A\&M}
\newacronym{epsbl}{EP-SBL}{}
\newacronym{epst}{EP-ST}{}
\newacronym{np}{NP}{number of pilots}
\newacronym{pp}{PP}{pilot percentage}
\newacronym{prb}{PRB}{physical resource block}
\newacronym{st}{ST}{single tap}
\newacronym{3pidft}{3-point IDFT}{three-point inverse discrete Fourier transform}
\newacronym{hst}{HST}{high-speed train}
\newacronym{eva}{EVA}{Extended Vehicular A}

\begin{document}

\title{On the Selection of Frequency Estimation Methods for OTFS Channel Estimation\\
\thanks{This work was conducted within the MiFuture project, which has received funding from the European Union’s Horizon Europe (HE) Marie
Skłodowska-Curie Actions MiFuture HORIZON-MSCA2022-DN-01, under Grant Agreement number 101119643 and YAHYA/6G HORIZON-MSCA-2022-PF-01, under Grant Agreement number 101109435. It was partially supported by FCT/MECI through national funds and when applicable co-funded EU funds under UID/50008: Instituto de Telecomunicações.}
}

% \author{Omid Aghda, Michal Szczachor, Dariusz Kania, Robin Shrestha, Mohd Adnan, João Guerreiro, Nuno Souto, Jin Nakazato, Rui Dinis}    
% \author{
% Omid  Aghda\IEEEauthorrefmark{1}\IEEEauthorrefmark{2},
% Michal Szczachor\IEEEauthorrefmark{1}\IEEEauthorrefmark{3},
% Dariusz Kania\IEEEauthorrefmark{4},
% Robin Shrestha\IEEEauthorrefmark{1}\IEEEauthorrefmark{2},
% Mohd Adnan\IEEEauthorrefmark{1}\IEEEauthorrefmark{5},
% João Guerreiro\IEEEauthorrefmark{2}\IEEEauthorrefmark{6},
% Nuno Souto\IEEEauthorrefmark{1}\IEEEauthorrefmark{2},
% Jin Nakazato\IEEEauthorrefmark{1}\IEEEauthorrefmark{2},
% Rui Dinis\IEEEauthorrefmark{1}\IEEEauthorrefmark{2},
% %
% \thanks{
% \IEEEauthorrefmark{1}Instituto de Telecomunicações,
% Lisboa, Portugal.
% }
% \thanks{
% \IEEEauthorrefmark{2}Universidade Nova de Lisboa,
% Monte da Caparica, 2829-516 Caparica, Portugal.
% }
% \thanks{
% \IEEEauthorrefmark{3}Innov'Com Laboratory,
% Sup'Com, University of Carthage, Tunis 1054, Tunisia.
% }
% \thanks{
% \IEEEauthorrefmark{4}University of Tokyo,
% Tokyo, Japan.
% }
% \thanks{
% \IEEEauthorrefmark{5}ISCTE-Instituto Universitário de Lisboa,
% 1649-026 Lisbon, Portugal.
% }
% \thanks{
% \IEEEauthorrefmark{6}Nokia, Wroclaw, Poland.
% }
% }

\author{
Omid Aghda\textsuperscript{1,2},
Michal Szczachor\textsuperscript{3},
Dariusz Kania\textsuperscript{3},
Robin Shrestha\textsuperscript{3},
Mohd Adnan\textsuperscript{3,4},
João Guerreiro\textsuperscript{1,2},
Nuno Souto\textsuperscript{1,5},
Jin Nakazato\textsuperscript{6},
and Rui Dinis\textsuperscript{1,2} 
\thanks{
\textsuperscript{1}Instituto de Telecomunicações,
Aveiro, Portugal.

\textsuperscript{2}Universidade Nova de Lisboa,
Monte da Caparica, 2829-516 Caparica, Portugal.

\textsuperscript{3}Nokia Solutions and Networks,
Mobile Infrastructure, 54-155 Wroc\l{}aw, Poland.

\textsuperscript{4}University of Aveiro,
3810-193 Aveiro, Portugal.

\textsuperscript{5}ISCTE-Instituto Universitário de Lisboa,
1649-026 Lisbon, Portugal.

\textsuperscript{6}Department of Electrical Engineering, Graduate School of Engineering, Tokyo University of Science

AI-assisted tools were used exclusively for grammar correction, proofreading, and language polishing of text originally written by the authors. No AI tools were used to
generate the scientific or technical content of this manuscript.

}

}

\markboth{Journal of \LaTeX\ Class Files,~Vol.~14, No.~8, August~2021}%
{Shell \MakeLowercase{\textit{et al.}}: A Sample Article Using IEEEtran.cls for IEEE Journals}


\maketitle

\begin{abstract}
	Channel estimation in orthogonal time frequency space (OTFS) modulation remains challenging, particularly when accounting for fractional delay and Doppler shifts. In our previous work, we proposed a pilot with a two-dimensional cyclic prefix (P2CP) for multiple-input multiple-output (MIMO)-OTFS modulation, enabling channel estimation through frequency estimation techniques. However, only the Aboutanios and Mulgrew (A\&M) frequency estimation algorithm was considered, and the evaluation was limited to a synthetic four-path channel model. In this paper, we investigate the application of different frequency estimation methods within the same pilot-based channel estimation framework. Specifically, we consider the A\&M algorithm, three-point inverse discrete Fourier transform (3-point IDFT) interpolation, and estimation of signal parameters via rotational invariance techniques (ESPRIT), comparing their channel estimation accuracy and computational complexity. Furthermore, we extend the numerical evaluation to the Extended Vehicular A (EVA) channel model to assess their performance under more realistic multipath propagation conditions. The results show that A\&M outperforms the other methods in both accuracy and computational complexity, while ESPRIT performs better under lower interference or with fewer channel paths.
\end{abstract}


\section{Introduction}
\Gls{otfs} modulation has emerged as a promising solution for time-varying channels, such as those encountered in \gls{hst}, \gls{uav}, and autonomous driving scenarios \cite{Hadani7925924,Alwis9397776}. Despite extensive research, channel estimation in \gls{otfs} systems remains an open research challenge, particularly in terms of estimation performance, computational complexity, and adaptability to realistic \gls{5g} and \gls{6g} wireless channel models \cite{Surveyaslandogan2025comprehensive}.

A major challenge in \gls{otfs} arises because signal processing for channel estimation and data detection is performed in the digital domain, where the delay and Doppler values of each wireless path may not align with integer sampling points. This misalignment, known as fractional delay and Doppler, distorts the perceived \gls{csi} and degrades the \gls{dd} channel sparsity~\cite{Guocheng11145903}, which in turn affects symbol detection performance. One class of methods estimates a virtual-tap-based channel representation by modeling the sampled \gls{dd} channel as a collection of integer-grid taps and recovering the corresponding coefficients using techniques such as threshold-based \gls{st} estimation \cite{Raviteja8671740, Kollengode8647394}, greedy sparse recovery algorithms \cite{Shen8727425, Aghda_conference_10334727}, and \gls{sbl}-based methods \cite{Zhao9184852}. Since these methods do not directly estimate the physical channel parameters, they may degrade channel equalization and data detection performance~\cite{AbbassiAghda2026AM}. Alternatively, the channel parameters, namely the delay, Doppler shift, and channel gain of each path, can be estimated directly. Different techniques have been proposed for this task, including interpolation-based refinement methods \cite{Jitsumatsu10920676, Zhang10279816} and \gls{sbl}-based methods~\cite{Wei_OGSBI_9738478,Shan10857972,Shan_Gesbi_10283794}. The main trade-off between these two approaches lies in estimation accuracy and computational complexity. Virtual-tap-based methods generally offer lower complexity at the cost of reduced accuracy, whereas off-grid estimation methods provide more accurate physical channel parameter estimates, making them particularly suitable for \gls{isac} applications, but at the expense of higher computational complexity.

Regardless of the estimation algorithm, pilot design presents another challenge. Conventional single-tone pilot designs, such as that proposed in \cite{Raviteja8671740}, result in a high \gls{papr} \cite{Aghda_journal_10614842}. To alleviate this issue, alternative pilot structures distribute the same total pilot power across multiple \gls{dd} bins, reducing the \gls{papr} while introducing different guard configurations and estimation procedures~\cite{Shen8727425,  Aghda_conference_10334727, Wei_OGSBI_9738478, Farhang10279828PCP}. Importantly, pilot design and channel estimation strategy are largely independent choices. Both \gls{ep} and spread-pilot structures can be combined with either virtual-tap-based estimation or approaches that estimate the true channel parameters.

To reduce the computational complexity of estimating the actual physical channel parameters rather than virtual-tap coefficients, it was shown in \cite{AbbassiAghda2026AM} that the channel estimation problem can be reformulated as a frequency estimation problem, enabling the application of frequency estimation techniques such as \gls{music}, \gls{esprit}, \gls{am}, and interpolation-based methods such as \gls{3pidft}, among others. However, this approach employed an \gls{ep} pilot design, resulting in a high \gls{papr}. In \cite{aghda2026orthogonalVTCFALL2026}, the \gls{papr} issue was addressed using a sequence-based pilot design, at the cost of increasing the pilot overhead to 50\% by allocating an entire frame to pilot transmission. To address this limitation, we proposed the \gls{p2cp} pilot design in \cite{aghdaOJVT2026}, which reduces both the pilot overhead and \gls{papr}.  However, only the \gls{am} algorithm was considered for channel estimation, and the evaluation was limited to a synthetic channel model with only four taps, which does not adequately represent realistic channel conditions.

In this paper, we extend our previous work in \cite{aghdaOJVT2026} by investigating the application of different frequency estimation methods within the proposed P2CP-based channel estimation framework. Specifically, we consider three frequency estimation algorithms, namely the \gls{am} algorithm \cite{Aboutanios1408177}, \gls{3pidft} interpolation \cite{Dariush6785974}, and \gls{esprit}. We compare their channel estimation accuracy and computational complexity to investigate the trade-offs associated with selecting different frequency estimation methods. Furthermore, unlike our previous work, where the evaluation was limited to a synthetic four-path channel, we consider the \gls{eva}  channel model specified in \cite{EVA3gpp36101} to assess the performance of these methods under more realistic multipath propagation conditions. 

The remainder of this paper is organized as follows. Section II presents the system model, followed by the pilot design in Section III. Section IV describes the channel estimation methods, while Section V analyzes their Computational Complexity. Section VI presents the Simulation Results, and Section VII concludes the paper.

The principal notation used throughout this paper is summarized in Table~\ref{tab:notation}. The MATLAB implementation of the proposed method is publicly available at \href{https://github.com/OmidAghda/OTFS_System_Model}{GitHub repository}.
\begin{table}[t]
	\caption{Notation Summary}
	\label{tab:notation}
	\centering
	\footnotesize
	\renewcommand{\arraystretch}{1.1}
	\begin{tabular}{c p{0.65\columnwidth}}
		\hline
		\textbf{Notation} & \textbf{Description} \\
		\hline
		$\mathbf{A}$, $\mathbf{a}$, $a$
		& Matrix, vector, and scalar, respectively. \\
		
		$\mathbf{a}[l]$
		& $l$-th element of $\mathbf{a}$. \\
		
		$\mathbf{A}[l,k]$
		& $(l,k)$-th element of $\mathbf{A}$ (row $l$, column $k$). \\
		
		$l$, $k$
		& Delay and Doppler indices, respectively; $l=0,\ldots,M-1$ and $k=0,\ldots,N-1$. \\
		
		$l_p$, $k_p$
		& Delay and Doppler indices of pilot sequence, respectively; $l_p=0,\ldots,M_p-1$ and $k_p=0,\ldots,N_p-1$. \\
		
		$\mathbf{A}[:,i]$
		& $i$-th column of $\mathbf{A}$. \\

		$(\cdot)^H$
		& Hermitian (conjugate transpose)  \\
		
		$\otimes$
		& Kronecker and Hadamard products, respectively. \\
		
		$\mathbf{F}_N$
		& $N$-point \gls{dft} matrix. \\
		
		$\mathcal{CN}(\mu,\sigma^2)$
		& Complex Gaussian distribution with mean $\mu$ and variance $\sigma^2$. \\
		
		$\mathbf{0}_M$, $\mathbf{I}_M$
		& All-zero vector of size $M$ and $M\times M$ identity matrix, respectively. \\
		
		$\mathbf{a}=\operatorname{vec}(\mathbf{A})$ 
		&Column-wise vectorization of matrix $\mathbf{A}$. \\ 
		
		$\mathbf{A}=\operatorname{vec}^{-1}_{B\times C}(\mathbf{a})$ 
		& Inverse vectorization of $\mathbf{a}$ into a $B\times C$ matrix, performed column-wise. \\
		\hline
	\end{tabular}
\end{table}

\section{System Model}
In \gls{otfs} modulation, information symbols are multiplexed in the \gls{dd} domain. To place this domain in context, it is a representation of the \gls{tf} domain under the \gls{sfft}. This change of representation involves a Fourier transform along the time axis and an inverse Fourier transform along the frequency axis. In the \gls{otfs} transceiver, the \gls{dd} domain is divided into $M$ and $N$ bins along the delay and Doppler axes, respectively. Each bin carries information symbols, pilot symbols, or both (superimposed pilot scheme \cite{Aghda_conference_10334727,Mishra9539066}), depending on the adopted resource allocation and pilot design. The $l$-th delay bin corresponds to a delay of $\tau=\frac{l}{M\Delta f}$. The $k$-th Doppler bin  corresponds to a Doppler shift of $\nu=\frac{k}{NT_s}$. Here, $\Delta f$ denotes the subcarrier spacing in the \gls{tf} domain. The available bandwidth is $B=M\Delta f$, and the frame duration is $T=NT_s$. The parameter $T_s$ denotes the \gls{otfs} subsymbol duration and satisfies $T_s\Delta f=1$. For further background, \cite{DDbook,HadaniBook10770784} discusses the wireless interpretation of the \gls{dd} domain and its relation to the \gls{tf} domain, while \cite{Bolcskei564174,janssen1988zak} develops its signal-processing foundations through the Zak transform.

In this paper, we consider a point-to-point \gls{mimo}-\gls{otfs} system with $N_t$ transmit antennas and $N_r$ receive antennas. We show the transmitted and received signal matrices by $\mathbf{X}_t \in \mathbb{C}^{M \times N}$, for $t=1,\ldots,N_t$, and $\mathbf{Y}_r \in \mathbb{C}^{M \times N}$, for $r=1,\ldots,N_r$, respectively. Their vectorized forms are $\mathbf{x}_t=\operatorname{vec}(\mathbf{X}_t)\in\mathbb{C}^{MN\times1}$ and $\mathbf{y}_r=\operatorname{vec}(\mathbf{Y}_r)\in\mathbb{C}^{MN\times1}$.

The channel is parameterized as follows. Each propagation path is characterized by a pair-dependent delay, Doppler shift, and complex gain. These gains are collected in $\mathbf{h}_{r,t}=[h_{1,r,t},\ldots,h_{Q,r,t}]^T\in\mathbb{C}^{Q\times1}$, where $h_{q,r,t}$ denotes the gain of the $q$-th path between transmit antenna $t$ and receive antenna $r$. The normalized delay and Doppler shift of this path are $l_{q,r,t}=B\tau_{q,r,t}$ and $k_{q,r,t}=T\nu_{q,r,t}$, respectively, where $\tau_{q,r,t}$ and $\nu_{q,r,t}$ denote its physical delay and Doppler shift. These normalized parameters are collected in $\mathbf{l}_{r,t}=[l_{1,r,t},\ldots,l_{Q,r,t}]^T\in\mathbb{R}^{Q\times1}$ and $\mathbf{k}_{r,t}=[k_{1,r,t},\ldots,k_{Q,r,t}]^T\in\mathbb{R}^{Q\times1}$. Each parameter is decomposed into integer and fractional parts as $l_{q,r,t}=l_{q,r,t}^I+l_{q,r,t}^F$ and $k_{q,r,t}=k_{q,r,t}^I+k_{q,r,t}^F$, with $l_{q,r,t}^I\in\mathbb{Z}\cap[0,l_{\max}]$, $k_{q,r,t}^I\in\mathbb{Z}\cap[-k_{\max},k_{\max}]$, and $l_{q,r,t}^F,k_{q,r,t}^F\in[-0.5,0.5]$. Here, $l_{\max}=\tau_{\max}B$ and $k_{\max}=\nu_{\max}T$ denote the maximum normalized delay and Doppler spread, respectively. Based, on all of these, the importance of pilot design that shapes the matrix $\mathbf{X}_{\mathrm{bc},t}$ is important because we need to be able to reach the kernel affected channel after 

With this notation, the \gls{io} equation at the $r$-th received antenna is expressed as \cite{aghdaOJVT2026} 
\begin{equation}
	\mathbf{y}_r = \sum_{t=1}^{N_t}\mathbf{X}_{\text{bc},t} \, \mathbf{W}\!\left(\mathbf{l}_{r,t}, \mathbf{k}_{r,t}\right)\mathbf{h}_{r,t} + \mathbf{z}_r 
	\label{eq:reformulated io equation}
\end{equation}
 where $\mathbf{z}_r\in\mathbb{C}^{MN\times1}$ is the \gls{awgn} vector at the $r$-th receive antenna, distributed as $\mathbf{z}_r\sim\mathcal{CN}(\mathbf{0}_{MN},\sigma^2\mathbf{I}_{MN})$ and 
 $\mathbf{X}_{\text{bc},t} \in \mathbb{C}^{MN \times MN}$ is a block-circulant matrix with $N$ blocks, each circulant of size $M \times M$, whose first column is given by $\mathbf{X}_{\text{bc},t}[:,1] =\mathbf{x}_t$. The matrix $\mathbf{W}\!\left(\mathbf{l}_{r,t},\mathbf{k}_{r,t}\right)$
 collects the vectors associated with the $Q$ propagation paths and
 is defined as
\begin{equation}
\scalebox{0.88}{$
    \mathbf{W}\!\left(\mathbf{l}_{r,t},\mathbf{k}_{r,t}\right)
    =
    \big[
        \mathbf{w}\!\left(l_{1,r,t}, k_{1,r,t}\right),
        \cdots,
        \mathbf{w}\!\left(l_{Q,r,t}, k_{Q,r,t}\right)
    \big]
    \in \mathbb{C}^{MN\times Q}.
$}
\end{equation}
Each vector $\mathbf{w}(l_{q,r,t},k_{q,r,t})\in
\mathbb{C}^{MN\times1}$ contains the products of the periodic
kernels $\zeta_M$ and $\zeta_N$, shifted by $l_{q,r,t}$ and
$k_{q,r,t}$, respectively. Its entries are given by
\begin{equation}
	\big[\mathbf{w}\!\left(l_{q,r,t}, k_{q,r,t}\right)\big]_{kM+l}
	= \zeta_M\!\left(l-l_{q,r,t}\right)
	\,\zeta_N\!\left(k-k_{q,r,t}\right).
    \label{eq:W(l,k)}
\end{equation}
Here, $\zeta_D(d)$ denotes the periodic kernel defined as
$\zeta_D(d)=\frac{1}{D}
\frac{1-\exp(-j2\pi d)}{1-\exp(-j2\pi d/D)}$.

\section{Pilot Design}
\begin{figure}[!t]
	\centering
	\begin{overpic}[width=0.5\textwidth,tics=10]{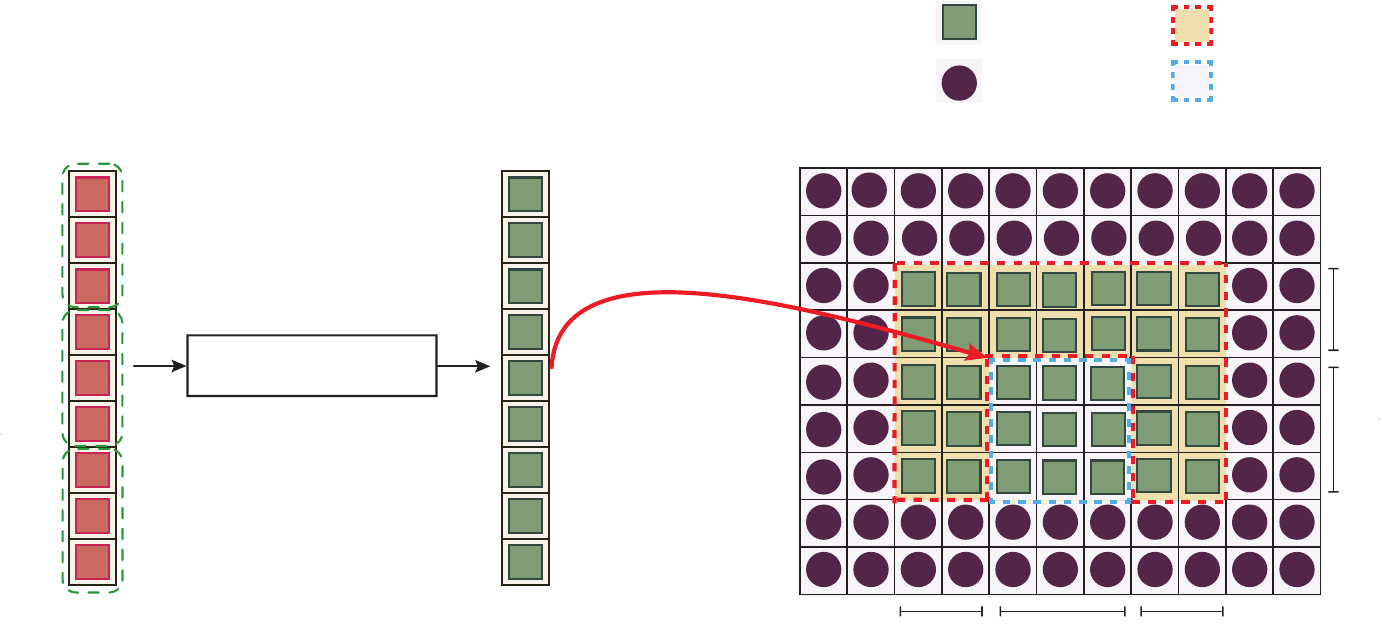}
		
		\put(5.7,-3){\scalebox{0.7}{(a)}}
        \put(36,-3){\scalebox{0.7}{(b)}}
        \put(75,-3){\scalebox{0.7}{(c)}}
		%% M axis
		\put(55.5,32.1){\scalebox{0.5}{$0$}}
		\put(55.5,28.4){\scalebox{0.5}{$1$}}
		\put(55.5,18.2){\scalebox{0.5}{$l_0$}}
		\put(52.2,4){\scalebox{0.5}{$M$}}
		\put(54.2,4){\scalebox{0.5}{$-$}}
		\put(56.1,4){\scalebox{0.5}{$1$}}

		%% N axis
		\put(59,34.8){\scalebox{0.5}{$0$}}
		\put(62.3,34.8){\scalebox{0.5}{$1$}}
		\put(72.2,34.8){\scalebox{0.5}{$k_0$}}
		\put(91.5,34.8){\scalebox{0.5}{$N$}}
		\put(93.5,34.8){\scalebox{0.5}{$-$}}
		\put(95.2,34.8){\scalebox{0.5}{$1$}}

		%% delay pilot
		\put(96.7,23){\scalebox{0.5}{$M_{cp}$}}
		\put(96.7,14.5){\scalebox{0.5}{$M_p$}}

		%% Doppler pilot
		\put(66.3,0){\scalebox{0.5}{$N_{cp}$}}
		\put(75,0){\scalebox{0.5}{$N_{p}$}}
		\put(84.5,0){\scalebox{0.5}{$N_{cp}$}}
		\put(71.3,43.8){\scalebox{0.5}{Pilot Symbols}}
		\put(71.3,39.7){\scalebox{0.5}{Data Symbols}}
		\put(88.5,43.8){\scalebox{0.5}{Pilot Region}}
		\put(88.5,39.7){\scalebox{0.5}{Guard Region}}
		
		\put(2,36){\scalebox{0.5}{(ZC sequence)}}
		\put(2,39){\scalebox{0.5}{$\mathbf{s}_t\in\mathbb{C}^{M_pN_p\times 1}$}}
		\put(33,36){\scalebox{0.5}{$\mathbf{p}_t\in\mathbb{C}^{M_p\times N_p}$}}
		\put(42,26.8){\scalebox{0.5}{$\mathrm{vec}^{-1}_{M_p\times N_p}(\mathbf{p}_t)$}	}
		\put(15.7,19.3){\scalebox{0.5}{$(\mathbf{F}_{M_p}\otimes\mathbf{F}_{N_p})^H\mathbf{s}_t$}				}
		\put(56,39.7){\scalebox{0.5}{$\mathbf{X}_t\in\mathbb{C}^{M\times N}$}}

		\put(5.7,31.8){\scalebox{0.29}{$\mathbf{s}_t[0]$}}
		\put(5.7,28.5){\scalebox{0.29}{$\mathbf{s}_t[1]$}}
		\put(5.7,25.2){\scalebox{0.29}{$\mathbf{s}_t[2]$}}
		\put(5.7,21.9){\scalebox{0.29}{$\mathbf{s}_t[3]$}}
		\put(5.7,18.6){\scalebox{0.29}{$\mathbf{s}_t[4]$}}
		\put(5.7,15.3){\scalebox{0.29}{$\mathbf{s}_t[5]$}}
		\put(5.7,12){\scalebox{0.29}{$\mathbf{s}_t[6]$}}
		\put(5.7,8.7){\scalebox{0.29}{$\mathbf{s}_t[7]$}}
		\put(5.7,5.4){\scalebox{0.29}{$\mathbf{s}_t[8]$}}

		\put(36.9,31.8){\scalebox{0.29}{$\mathbf{p}_t[0]$}}
		\put(36.9,28.5){\scalebox{0.29}{$\mathbf{p}_t[1]$}}
		\put(36.9,25.2){\scalebox{0.29}{$\mathbf{p}_t[2]$}}
		\put(36.9,21.9){\scalebox{0.29}{$\mathbf{p}_t[3]$}}
		\put(36.9,18.6){\scalebox{0.29}{$\mathbf{p}_t[4]$}}
		\put(36.9,15.3){\scalebox{0.29}{$\mathbf{p}_t[5]$}}
		\put(36.9,12){\scalebox{0.29}{$\mathbf{p}_t[6]$}}
		\put(36.9,8.7){\scalebox{0.29}{$\mathbf{p}_t[7]$}}
		\put(36.9,5.4){\scalebox{0.29}{$\mathbf{p}_t[8]$}}

		\put(65.35,25){\scalebox{0.29}{$\mathbf{p}_t[4]$}}
		\put(65.35,21.75){\scalebox{0.29}{$\mathbf{p}_t[5]$}}
		\put(65.35,18.3){\scalebox{0.29}{$\mathbf{p}_t[3]$}}
		\put(65.35,14.85){\scalebox{0.29}{$\mathbf{p}_t[4]$}}
		\put(65.35,11.4){\scalebox{0.29}{$\mathbf{p}_t[5]$}}
		
		\put(68.7,25){\scalebox{0.29}{$\mathbf{p}_t[7]$}}
		\put(68.7,21.75){\scalebox{0.29}{$\mathbf{p}_t[8]$}}
		\put(68.7,18.3){\scalebox{0.29}{$\mathbf{p}_t[6]$}}
		\put(68.7,14.85){\scalebox{0.29}{$\mathbf{p}_t[7]$}}
		\put(68.7,11.4){\scalebox{0.29}{$\mathbf{p}_t[8]$}}

		\put(72.3,25){\scalebox{0.29}{$\mathbf{p}_t[1]$}}
		\put(72.3,21.75){\scalebox{0.29}{$\mathbf{p}_t[2]$}}
		\put(72.3,18.3){\scalebox{0.29}{$\mathbf{p}_t[0]$}}
		\put(72.3,14.85){\scalebox{0.29}{$\mathbf{p}_t[1]$}}
		\put(72.3,11.4){\scalebox{0.29}{$\mathbf{p}_t[2]$}}

		\put(75.6,25){\scalebox{0.29}{$\mathbf{p}_t[4]$}}
		\put(75.6,21.75){\scalebox{0.29}{$\mathbf{p}_t[5]$}}
		\put(75.6,18.3){\scalebox{0.29}{$\mathbf{p}_t[3]$}}
		\put(75.6,14.85){\scalebox{0.29}{$\mathbf{p}_t[4]$}}
		\put(75.6,11.4){\scalebox{0.29}{$\mathbf{p}_t[5]$}}
		
		\put(79.1,25){\scalebox{0.29}{$\mathbf{p}_t[7]$}}
		\put(79.1,21.75){\scalebox{0.29}{$\mathbf{p}_t[8]$}}
		\put(79.1,18.3){\scalebox{0.29}{$\mathbf{p}_t[6]$}}
		\put(79.1,14.85){\scalebox{0.29}{$\mathbf{p}_t[7]$}}
		\put(79.1,11.4){\scalebox{0.29}{$\mathbf{p}_t[8]$}}
		
		\put(82.4,25){\scalebox{0.29}{$\mathbf{p}_t[1]$}}
		\put(82.4,21.75){\scalebox{0.29}{$\mathbf{p}_t[2]$}}
		\put(82.4,18.3){\scalebox{0.29}{$\mathbf{p}_t[0]$}}
		\put(82.4,14.85){\scalebox{0.29}{$\mathbf{p}_t[1]$}}
		\put(82.4,11.4){\scalebox{0.29}{$\mathbf{p}_t[2]$}}
		
		\put(85.9,25){\scalebox{0.29}{$\mathbf{p}_t[4]$}}
		\put(85.9,21.75){\scalebox{0.29}{$\mathbf{p}_t[5]$}}
		\put(85.9,18.3){\scalebox{0.29}{$\mathbf{p}_t[3]$}}
		\put(85.9,14.85){\scalebox{0.29}{$\mathbf{p}_t[4]$}}
		\put(85.9,11.4){\scalebox{0.29}{$\mathbf{p}_t[5]$}}
		
	\end{overpic}
	\caption{Illustration of proposed P2CP pilot design at $t$-th transmit antenna in the DD domain using $M_p=N_p=3$ for visualization,
while the notation is kept general. a) ZC sequence as diagonal elements of $\mathbf{\tilde{X}}_{\mathrm{bc},t}$, b) precoded pilot sequence $\mathbf{p}_t$, c) DD domain representation of $\mathbf{X}_t$}
	\label{fig_1}
\end{figure}
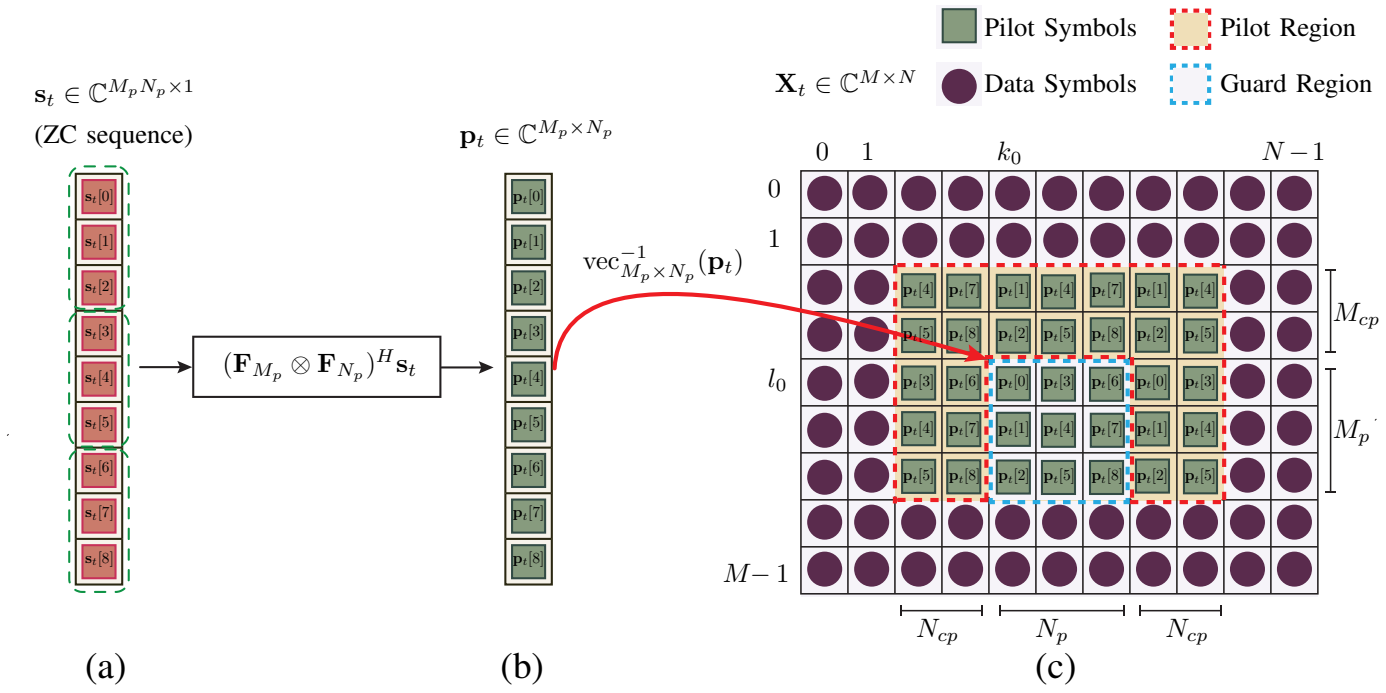
In this section, we introduce the proposed \gls{p2cp} structure for the
\gls{mimo}-\gls{otfs} system. By adding \gls{cp} in both the delay and
Doppler domains, the proposed pilot design enables the application of
frequency estimation algorithms to estimate the delay and Doppler
parameters from the kernel defined in \eqref{eq:W(l,k)}.

The proposed pilot design is illustrated in Fig.~\ref{fig_1}.
First, for each transmit antenna $t$, a \gls{zc} sequence
$\mathbf{s}_t\in\mathbb{C}^{M_pN_p\times 1}$ is generated with a root index
distinct from those assigned to the other transmit antennas, as shown
in Fig.~\ref{fig_1}(a). The sequence is then precoded as
\begin{equation}
    \mathbf{p}_t
    = (\mathbf{F}_{N_p}\otimes\mathbf{F}_{M_p})^{H}\mathbf{s}_t .
    \label{eq:pilot vector}
\end{equation}
The resulting vector $\mathbf{p}_t$, shown in Fig.~\ref{fig_1}(b),
contains the pilot symbols in the \gls{dd} domain.
Next, $\mathbf{p}_t$ is reshaped into a matrix
$\mathbf{P}_t=\operatorname{vec}^{-1}_{M_p\times N_p}(\mathbf{p}_t)$
and allocated to the \textit{pilot region} of the \gls{dd} resource
grid $\mathbf{X}_t$, as illustrated in Fig.~\ref{fig_1}(c).
This region occupies the delay indices
$\mathcal{L}=\{l_0,\ldots,l_0+M_p-1\}$
and Doppler indices
$\mathcal{K}=\{k_0,\ldots,k_0+N_p-1\}$,
where $l_0$ and $k_0$ denote the starting indices of the pilot region,
respectively.
Finally, the \textit{guard regions} are constructed through cyclic
extensions of $\mathbf{P}_t$, consisting of $M_{cp}$ rows above
the pilot region and $N_{cp}$ columns on either side, as shown
in Fig.~\ref{fig_1}(c).

\begin{figure}[!t]
	\centering
	\begin{overpic}[width=0.5\textwidth,tics=10]{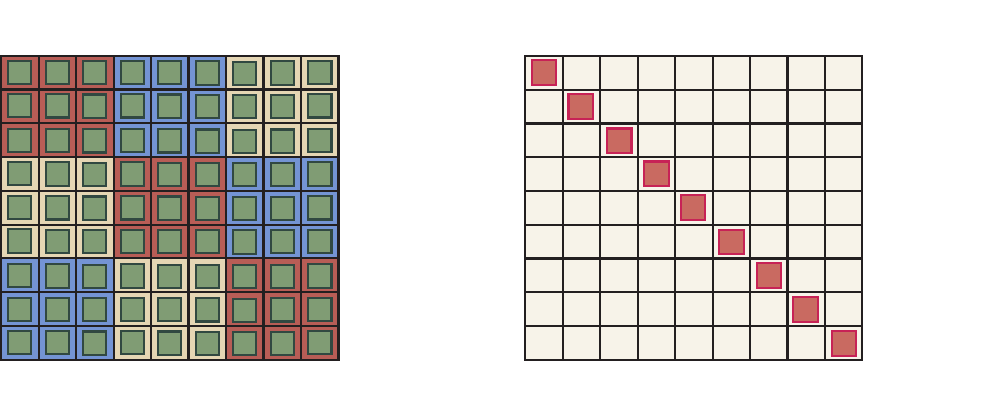}

		%% M axis
		\put(7,37.5){\scalebox{0.5}{$\mathbf{\tilde{X}}_{\mathrm{bc},t}\in\mathbb{C}^{M_pN_p\times M_pN_p}$}}		
		\put(59,37.5){\scalebox{0.5}{$\text{diag}(\mathbf{s}_t)\in\mathbb{C}^{M_pN_p\times M_pN_p}$}}		
		\put(34.5,19.5){\scalebox{0.4}{$\bm{=}$}}
		% \put(35,37.5){\scalebox{0.8}{$\bm{=}$}}
		\put(42.2,19.8){\scalebox{0.4}{$(\mathbf{F}_{M_p}\otimes\mathbf{F}_{N_p})^H$}}
		% \put(39,37.5){\scalebox{0.5}{$(\mathbf{F}_{M_p}\otimes\mathbf{F}_{N_p})^H$}}
		\put(88,19.8){\scalebox{0.4}{$(\mathbf{F}_{M_p}\otimes\mathbf{F}_{N_p})$}}
        \put(36.3,19.8){\scalebox{0.35}{$\sqrt{M_pN_p}$}}

		\put(0.9,33.8){\scalebox{0.29}{$\mathbf{p}_t[0]$}}
		\put(0.9,30.5){\scalebox{0.29}{$\mathbf{p}_t[1]$}}
		\put(0.9,27.1){\scalebox{0.29}{$\mathbf{p}_t[2]$}}
		\put(0.9,23.7){\scalebox{0.29}{$\mathbf{p}_t[3]$}}
		\put(0.9,20.2){\scalebox{0.29}{$\mathbf{p}_t[4]$}}
		\put(0.9,17){\scalebox{0.29}{$\mathbf{p}_t[5]$}}
		\put(0.9,13.45){\scalebox{0.29}{$\mathbf{p}_t[6]$}}
		\put(0.9,10.1){\scalebox{0.29}{$\mathbf{p}_t[7]$}}
		\put(0.9,6.65){\scalebox{0.29}{$\mathbf{p}_t[8]$}}

		\put(4.7,33.8){\scalebox{0.29}{$\mathbf{p}_t[2]$}}
		\put(4.7,30.5){\scalebox{0.29}{$\mathbf{p}_t[0]$}}
		\put(4.7,27.1){\scalebox{0.29}{$\mathbf{p}_t[1]$}}
		\put(4.7,23.7){\scalebox{0.29}{$\mathbf{p}_t[5]$}}
		\put(4.7,20.2){\scalebox{0.29}{$\mathbf{p}_t[3]$}}
		\put(4.7,17){\scalebox{0.29}{$\mathbf{p}_t[4]$}}
		\put(4.7,13.45){\scalebox{0.29}{$\mathbf{p}_t[8]$}}
		\put(4.7,10.1){\scalebox{0.29}{$\mathbf{p}_t[6]$}}
		\put(4.7,6.65){\scalebox{0.29}{$\mathbf{p}_t[7]$}}

		\put(8.4,33.8){\scalebox{0.29}{$\mathbf{p}_t[1]$}}
		\put(8.4,30.5){\scalebox{0.29}{$\mathbf{p}_t[2]$}}
		\put(8.4,27.1){\scalebox{0.29}{$\mathbf{p}_t[0]$}}
		\put(8.4,23.7){\scalebox{0.29}{$\mathbf{p}_t[4]$}}
		\put(8.4,20.2){\scalebox{0.29}{$\mathbf{p}_t[5]$}}
		\put(8.4,17){\scalebox{0.29}{$\mathbf{p}_t[3]$}}
		\put(8.4,13.45){\scalebox{0.29}{$\mathbf{p}_t[7]$}}
		\put(8.4,10.1){\scalebox{0.29}{$\mathbf{p}_t[8]$}}
		\put(8.4,6.65){\scalebox{0.29}{$\mathbf{p}_t[6]$}}

		\put(12.2,33.8){\scalebox{0.29}{$\mathbf{p}_t[6]$}}
		\put(12.2,30.5){\scalebox{0.29}{$\mathbf{p}_t[7]$}}
		\put(12.2,27.1){\scalebox{0.29}{$\mathbf{p}_t[8]$}}
		\put(12.2,23.7){\scalebox{0.29}{$\mathbf{p}_t[0]$}}
		\put(12.2,20.2){\scalebox{0.29}{$\mathbf{p}_t[1]$}}
		\put(12.2,17){\scalebox{0.29}{$\mathbf{p}_t[2]$}}
		\put(12.2,13.45){\scalebox{0.29}{$\mathbf{p}_t[3]$}}
		\put(12.2,10.1){\scalebox{0.29}{$\mathbf{p}_t[4]$}}
		\put(12.2,6.65){\scalebox{0.29}{$\mathbf{p}_t[5]$}}
		
		\put(16,33.8){\scalebox{0.29}{$\mathbf{p}_t[8]$}}
		\put(16,30.5){\scalebox{0.29}{$\mathbf{p}_t[6]$}}
		\put(16,27.1){\scalebox{0.29}{$\mathbf{p}_t[7]$}}
		\put(16,23.7){\scalebox{0.29}{$\mathbf{p}_t[2]$}}
		\put(16,20.2){\scalebox{0.29}{$\mathbf{p}_t[0]$}}
		\put(16,17){\scalebox{0.29}{$\mathbf{p}_t[1]$}}
		\put(16,13.45){\scalebox{0.29}{$\mathbf{p}_t[5]$}}
		\put(16,10.1){\scalebox{0.29}{$\mathbf{p}_t[3]$}}
		\put(16,6.65){\scalebox{0.29}{$\mathbf{p}_t[4]$}}
		
		\put(19.8,33.8){\scalebox{0.29}{$\mathbf{p}_t[7]$}}
		\put(19.8,30.5){\scalebox{0.29}{$\mathbf{p}_t[8]$}}
		\put(19.8,27.1){\scalebox{0.29}{$\mathbf{p}_t[6]$}}
		\put(19.8,23.7){\scalebox{0.29}{$\mathbf{p}_t[1]$}}
		\put(19.8,20.2){\scalebox{0.29}{$\mathbf{p}_t[2]$}}
		\put(19.8,17){\scalebox{0.29}{$\mathbf{p}_t[0]$}}
		\put(19.8,13.45){\scalebox{0.29}{$\mathbf{p}_t[4]$}}
		\put(19.8,10.1){\scalebox{0.29}{$\mathbf{p}_t[5]$}}
		\put(19.8,6.65){\scalebox{0.29}{$\mathbf{p}_t[3]$}}
		
		\put(23.5,33.8){\scalebox{0.29}{$\mathbf{p}_t[3]$}}
		\put(23.5,30.5){\scalebox{0.29}{$\mathbf{p}_t[4]$}}
		\put(23.5,27.1){\scalebox{0.29}{$\mathbf{p}_t[5]$}}
		\put(23.5,23.7){\scalebox{0.29}{$\mathbf{p}_t[6]$}}
		\put(23.5,20.2){\scalebox{0.29}{$\mathbf{p}_t[7]$}}
		\put(23.5,17){\scalebox{0.29}{$\mathbf{p}_t[8]$}}
		\put(23.5,13.45){\scalebox{0.29}{$\mathbf{p}_t[0]$}}
		\put(23.5,10.1){\scalebox{0.29}{$\mathbf{p}_t[1]$}}
		\put(23.5,6.65){\scalebox{0.29}{$\mathbf{p}_t[2]$}}

		\put(27.4,33.8){\scalebox{0.29}{$\mathbf{p}_t[5]$}}
		\put(27.4,30.5){\scalebox{0.29}{$\mathbf{p}_t[3]$}}
		\put(27.4,27.1){\scalebox{0.29}{$\mathbf{p}_t[4]$}}
		\put(27.4,23.7){\scalebox{0.29}{$\mathbf{p}_t[8]$}}
		\put(27.4,20.2){\scalebox{0.29}{$\mathbf{p}_t[6]$}}
		\put(27.4,17){\scalebox{0.29}{$\mathbf{p}_t[7]$}}
		\put(27.4,13.45){\scalebox{0.29}{$\mathbf{p}_t[2]$}}
		\put(27.4,10.1){\scalebox{0.29}{$\mathbf{p}_t[0]$}}
		\put(27.4,6.65){\scalebox{0.29}{$\mathbf{p}_t[1]$}}

		\put(31.1,33.8){\scalebox{0.29}{$\mathbf{p}_t[4]$}}
		\put(31.1,30.5){\scalebox{0.29}{$\mathbf{p}_t[5]$}}
		\put(31.1,27.1){\scalebox{0.29}{$\mathbf{p}_t[3]$}}
		\put(31.1,23.7){\scalebox{0.29}{$\mathbf{p}_t[7]$}}
		\put(31.1,20.2){\scalebox{0.29}{$\mathbf{p}_t[8]$}}
		\put(31.1,17){\scalebox{0.29}{$\mathbf{p}_t[6]$}}
		\put(31.1,13.45){\scalebox{0.29}{$\mathbf{p}_t[1]$}}
		\put(31.1,10.1){\scalebox{0.29}{$\mathbf{p}_t[2]$}}
		\put(31.1,6.65){\scalebox{0.29}{$\mathbf{p}_t[0]$}}

		\put(53.8,33.8){\scalebox{0.29}{$\mathbf{s}_t[0]$}}
		\put(57.6,30.4){\scalebox{0.29}{$\mathbf{s}_t[1]$}}
		\put(61.4,27){\scalebox{0.29}{$\mathbf{s}_t[2]$}}
		\put(65.1,23.6){\scalebox{0.29}{$\mathbf{s}_t[3]$}}
		\put(68.8,20.2){\scalebox{0.29}{$\mathbf{s}_t[4]$}}
		\put(72.8,16.8){\scalebox{0.29}{$\mathbf{s}_t[5]$}}
		\put(76.6,13.4){\scalebox{0.29}{$\mathbf{s}_t[6]$}}
		\put(80.2,10){\scalebox{0.29}{$\mathbf{s}_t[7]$}}
		\put(84.1,6.6){\scalebox{0.29}{$\mathbf{s}_t[8]$}}

	\end{overpic}
	\caption{Illustration of $\mathbf{\tilde{X}}_{\mathrm{bc},t}$ and its eigendecomposition into $\mathrm{diag}(\mathbf{s}_t)$ for $M_p=N_p=3$, while retaining general notation. The Figure is also illustrating  Eq. \eqref{eq:Xbc_P construction}}
	\label{fig_2}
\end{figure}
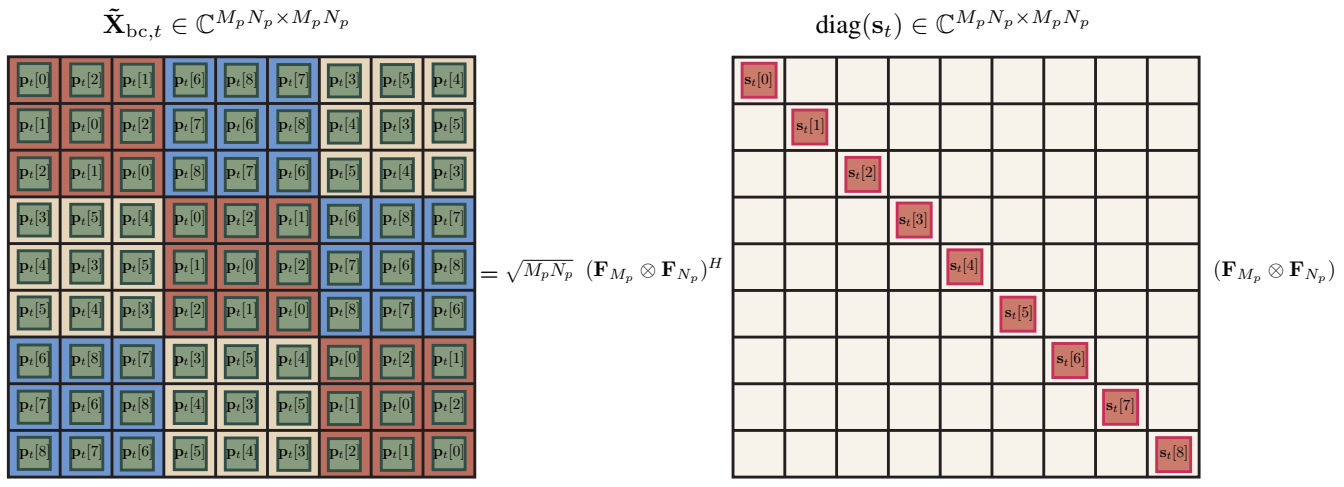

The precoding operation in \eqref{eq:pilot vector} is chosen such that
the block-circulant matrix associated with the pilot symbols admits
the eigendecomposition
\begin{equation}
    \widetilde{\mathbf{X}}_{\mathrm{bc},t}
    = \sqrt{M_pN_p}\,
    (\mathbf{F}_{N_p}\otimes\mathbf{F}_{M_p})^{H}
    \operatorname{diag}(\mathbf{s}_t)
    (\mathbf{F}_{N_p}\otimes\mathbf{F}_{M_p}).
    \label{eq:Xbc_P construction}
\end{equation} 
as illustrated in Fig.~\ref{fig_2}.
Since the \gls{zc} sequence has constant-modulus elements, i.e.,
$|\mathbf{s}_t[i]|=1$, the resulting matrix satisfies
\begin{equation}
    \widetilde{\mathbf{X}}_{\mathrm{bc},t}^{H}
    \widetilde{\mathbf{X}}_{\mathrm{bc},t}
    = M_pN_p\mathbf{I}_{M_pN_p}.
\end{equation}
This scaled-unitary property enables SNR enhancement in the pilot
region after matched filtering and facilitates the application of frequency estimation
algorithms to the kernel $\zeta(\cdot)$ defined in
\eqref{eq:W(l,k)}.

Following \cite{aghdaOJVT2026}, the I/O relation for the received
samples within the pilot region can be approximated as
\begin{equation}
    \mathbf{y}_{r,\mathrm{P}}
    = \sum_{t=1}^{N_t}
    \mathbf{\tilde{X}}_{\mathrm{bc},t}
    \mathbf{\tilde{W}}\!\left(\mathbf{l}_{r,t},\mathbf{k}_{r,t}\right)
    \mathbf{h}_{r,t}
    + \mathbf{e}_r
    + \mathbf{z}_{r,\mathrm{P}},
    \label{eq:reformulated io equation_reduced_apprx}
\end{equation}
where $\mathbf{y}_{r,\mathrm{P}}$ and $\mathbf{z}_{r,\mathrm{P}}$
denote the received signal and noise vectors, respectively,
obtained by retaining only the samples corresponding to the
delay indices $l\in\mathcal{L}$ and Doppler indices
$k\in\mathcal{K}$, while $\mathbf{e}_r$ denotes the approximation
error. The matrix $\mathbf{\tilde{X}}_{\mathrm{bc},t}\in
\mathbb{C}^{M_pN_p\times M_pN_p}$ is obtained by retaining
the rows and columns of $\mathbf{X}_{\mathrm{bc},t}$
indexed by $l\in\mathcal{L}$ and $k\in\mathcal{K}$.
Furthermore,
$\mathbf{\tilde{W}}\in\mathbb{C}^{M_pN_p\times Q}$
is the approximated channel matrix, whose columns are given by
\begin{equation}
    \mathbf{\tilde{W}}\!\left(\mathbf{l}_{r,t},\mathbf{k}_{r,t}\right)
    =
    \big[
    \mathbf{\tilde{w}}\!\left(l_{1,r,t},k_{1,r,t}\right),
    \ldots,
    \mathbf{\tilde{w}}\!\left(l_{Q,r,t},k_{Q,r,t}\right)
    \big],
    \label{eq:approximated label}
\end{equation}
where
\begin{equation}
    \big[\mathbf{\tilde{w}}\!\left(l_{q,r,t},k_{q,r,t}\right)\big]_{k_pM_p+l_p}
    =
    \zeta_{M_p}\!\left(l_p-l_{q,r,t}\right)
    \zeta_{N_p}\!\left(k_p-k_{q,r,t}\right).
\end{equation}

\section{Channel Estimation}
\begin{figure}[!t]
	\centering
	\resizebox{\columnwidth}{!}{%
		\begin{tikzpicture}[
			x=1mm, y=1mm, font=\footnotesize,
			block/.style={draw, fill=black!4, align=center,
				minimum height=11mm, inner xsep=1.2mm, inner ysep=1mm},
			sum/.style={draw, circle, minimum size=5mm, inner sep=0pt},
			wire/.style={-{Latex[length=1.5mm]}, line width=.55pt},
			lab/.style={inner sep=1pt}
			]
			% The original observation feeds every Tx row.
			\draw[line width=.55pt] (0,20) -- (0,-73);
			\node[lab,above] at (0,20) {$\mathbf{y}_{r,\mathrm P}$};
			
			% Representative rows: Tx 1, Tx 2, ..., Tx N_t.
			\foreach \row/\tx/\yy in {a/1/0,b/2/-30,c/{N_t}/-73} {
				\node[sum] (sum-\row) at (12,\yy) {$\Sigma$};
				\node[block,minimum width=26mm] (mf-\row) at (37,\yy)
				{Matched filter\\[2pt]
					\scalebox{0.8}{$\mathbf{y}_{r,\tx}^{g}
						=\widetilde{\mathbf{X}}_{\mathrm{bc},\tx}^{H}
						\mathbf{v}_{r,\tx}^{g}$}};
				\node[block,minimum width=20mm] (est-\row) at (62.5,\yy)
				{2D frequency\\estimation\\algorithm};
				\node[block,minimum width=15mm] (bank-\row) at (84,\yy)
				{Update \scalebox{0.8}{$\mathbf{\hat{h}}_{r,\tx}$,}\\ \scalebox{0.8}{ $\mathbf{\hat{l}}_{r,\tx}$, $\mathbf{\hat{k}}_{r,\tx}$}};
				
				\draw[wire] (0,\yy)
				-- node[lab,above] {} (sum-\row.west);
				\fill (0,\yy) circle[radius=.42mm];
				\node[lab] at (8.4,{\yy-2.2}) {$+$};
				\node[lab] at (14.7,{\yy+4}) {$-$};
				
				\draw[wire] (sum-\row.east)
				-- node[lab,above] {\scalebox{0.8}{$\mathbf{v}_{r,\tx}^{g}$}} (mf-\row.west);
				\draw[wire] (mf-\row.east) -- (est-\row.west);
				\draw[wire] (est-\row.east) -- (bank-\row.west);
			}
			
			% Each reconstructor excludes the Tx of the row it feeds.
			\foreach \row/\tx/\yy in {a/1/15,b/2/-15,c/{N_t}/-58} {
				\node[block,minimum width=38mm] (rec-\row) at (49,\yy)
				{Reconstruct channel affected pilots\\[2pt]
				\scalebox{0.8}{	$\displaystyle
					\sum_{t'\ne\tx}
					\mathbf{X}_{\text{bc},t',\mathrm{P}} \, \mathbf{W}\!\left(\mathbf{\hat{l}}_{r,t'}, \mathbf{\hat{k}}_{r,t'}\right)\mathbf{\hat{h}}_{r,t'}
					$}};
				\coordinate (tap-\row) at (84,\yy);
				\draw[wire] (tap-\row) -- (rec-\row.east);
				\draw[wire] (rec-\row.west) -- (12,\yy) -- (sum-\row.north);
			}
			
			% The right-hand path carries the full estimate bank.
			\draw[wire] (84,25) node[lab,above] {Initialize estimates to zero} -- (tap-a);
			\draw[wire] (tap-a) -- (bank-a.north);
			\draw[wire] (bank-a.south) -- (tap-b) -- (bank-b.north);
			
			\node[inner sep=1pt] (more) at (84,-44) {$\vdots$};
			\node[lab,anchor=east] at (79,-44)
			{for $t = 3,\ldots,N_t-1$};
			\draw[wire] (bank-b.south) -- (more.north);
			\draw[line width=.55pt] (more.south) -- (tap-c);
			\draw[wire] (tap-c) -- (bank-c.north);
			
			% End of sweep: return the bank to Tx 1, or output it.
			\coordinate (finish) at (84,-81);
			\draw[wire] (bank-c.south) -- (finish) -- (84,-87)
			node[lab,below] {Final estimates ($g=G$)};
			\draw[wire] (finish) -- (95,-81) -- (95,15) -- (tap-a);
			\node[lab,rotate=90] at (98,-33) {Next antenna iteration ($g<G$)};
			
			\foreach \point in {tap-a,tap-b,tap-c,finish}
			\fill (\point) circle[radius=.42mm];
		\end{tikzpicture}%
	}
	\caption{Channel estimation algorithm corresponding to the proposed P2CP pilot design}
	\label{fig:gs-mimo-otfs-estimator}
\end{figure}
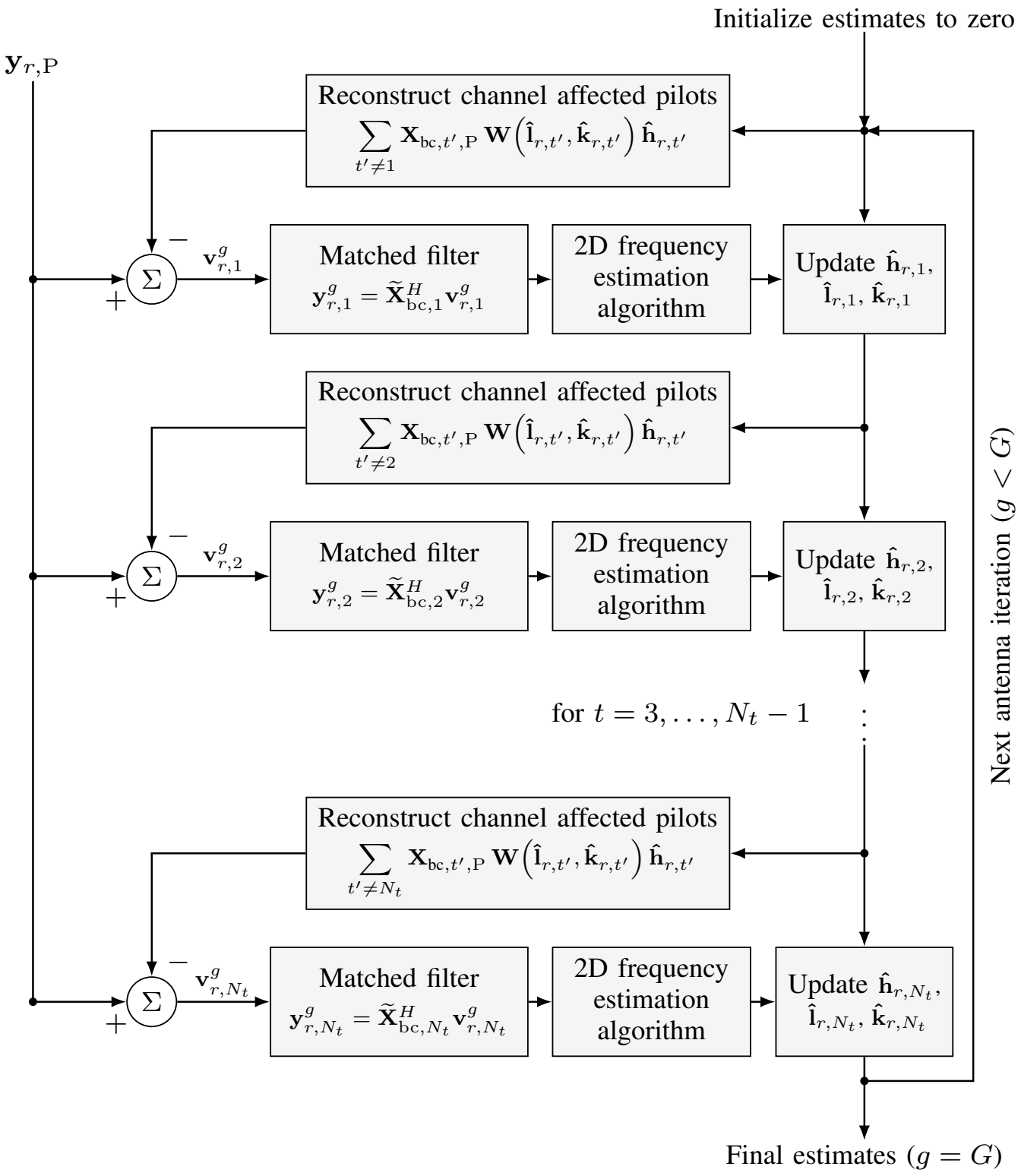

In this section, we estimate the channel parameters between the $t$-th transmit antenna and the $r$-th receive antenna.
As we mentioned the proposed pilot design allows us of the match filtering in the receiver and then application of frequency estimation method. The whole frequency estimation algorithm that accomponies this pilot design is presented in Fig.~\ref{fig:gs-mimo-otfs-estimator}.  When estimating the channel, the contributions of the previously estimated channels from the other transmit antennas are removed from the received signal. These inter-antenna interference-cancellation iterations are indexed by $g=1,\ldots,G$, where $G$ denotes their total number.

Let $\mathbf{X}_{\text{bc},t,\mathrm{P}}\in\mathbb{C}^{M_pN_p\times MN}$  denote the pilot-only counterpart  of $\mathbf{X}_{\text{bc},t}$ (meaning all data valeus set to zero) retaining only rows associated to pilot region in $l\in\mathcal{L}$ and $k\in\mathcal{K}$ . Thus, it contains the contributions of the pilot array and its cyclic extensions within the pilot region.
The vectors ${\mathbf{\hat{l}}}_{r,t}=[\hat{l}_{1,r,t},\ldots,\hat{l}_{Q,r,t}]^T\in\mathbb{R}^{Q\times1}$ and ${\mathbf{\hat{k}}}_{r,t}=[\hat{k}_{1,r,t},\ldots,\hat{k}_{Q,r,t}]^T\in\mathbb{R}^{Q\times1}$ denote the current estimates of the channel delay and Doppler parameters, respectively.
At the $g$-th inter-antenna iteration, the pilot-region residual associated with the $t$-th transmit antenna and the $r$-th receive antenna is
\begin{equation}
	\begin{split}
		\mathbf{v}_{r,t}^{g}
		=
		\mathbf{y}_{r,\mathrm{P}}
		-
		\sum_{\substack{t'=1\\t'\neq t}}^{N_t}
		\mathbf{X}_{\text{bc},t,\mathrm{P}} \, \mathbf{W}\!\left(\mathbf{\hat{l}}_{r,t'}, \mathbf{\hat{k}}_{r,t'}\right)\mathbf{\hat{h}}_{r,t'} \in\mathbb{C}^{M_pN_p\times 1}
	\end{split}
	\label{eq:antenna_residual}
\end{equation}

Here, $\hat{\mathbf{h}}_{r,t'} = [\hat{h}_{1,r,t'},\ldots,\hat{h}_{Q,r,t'}]^T \in\mathbb{C}^{Q\times1}$ is the current estimate of the channel gains between transmit antenna $t'$ and receive antenna $r$.
Before the first inter-antenna iteration, all path estimates are initialized to zero. They are subsequently updated
in place while the transmit antennas are processed in the order
$t=1,\ldots,N_t$. Thus, the most recently available estimates are used
in \eqref{eq:antenna_residual}, corresponding to Gauss-Seidel
interference cancellation \cite{saad2003iterative}.

The matched-filter output is then obtained as
\begin{equation}
    \mathbf{y}_{r,t}^{g}
    =
    \mathbf{\tilde{X}}_{\mathrm{bc},t}^{H}
    \mathbf{v}_{r,t}^{g}
    \in\mathbb{C}^{M_pN_p\times 1}.
    \label{eq:matched_filter_observation}
\end{equation}
The corresponding matrix representation is given by
$\mathbf{Y}_{r,t}^{g}
= \operatorname{vec}^{-1}_{M_p\times N_p}
\!\left(\mathbf{y}_{r,t}^{g}\right)$.

At this stage, any \gls{2d} frequency estimation method can be applied to $\mathbf{Y}_{r,t}^g$, using the approximated kernel defined in \eqref{eq:approximated label}, to estimate the channel delays, Doppler shifts, and gains.

\section{Computational Complexity}
The estimators differ in the frequency-estimation block. We compare
the 2D-\gls{esprit} method of \cite{RouquetteEsprit890367}, the modified
2D-\gls{am} algorithm used in \cite{aghdaOJVT2026}, and a 2D-\gls{3pidft}
method based on \cite{Dariush6785974}. Both 2D-\gls{am} and
2D-\gls{3pidft} estimate the channel taps sequentially and use multipath
interference cancellation, as in \cite{aghdaOJVT2026}, to mitigate
interference from the other taps. In contrast, 2D-\gls{esprit} estimates
all \gls{dd} pairs jointly and does not require this cancellation step.

We measure computational complexity in terms of complex multiplications.
Let $L=M_pN_p$ denote the number of pilot-grid samples, and $J$ the number of interference-cancellation
of paths.
Since both sequential methods update all $Q$ taps in each of the $J$
passes, their total complexities include a factor of $JQ$.

The total complexity of 2D-\gls{am} is
$
    \mathcal{O}\!\left(JQ\bigl[M_p+N_p+LQ\bigr]\right),
$
whereas that of 2D-\gls{3pidft} is
$
    \mathcal{O}\!\left(
        JQ\bigl[N_p\log N_p+M_p\log M_p+LQ\bigr]
    \right).
$

The total complexity of 2D-\gls{esprit} is
$
    \mathcal{O}\!\left(L\log L+WT\min(W,T)+LQ^2\right),
$
where $W=EF$ is the number of samples per observation window and
$T=2(M_p-E+1)(N_p-F+1)$ is the number of snapshots after
forward--backward augmentation. Here, $E$ and $F$ are the observation-window
lengths along the delay and Doppler dimensions, respectively. The three
terms correspond to the inverse \gls{2d} FFT, the economy SVD of the augmented
snapshot matrix, and the joint least-squares estimation of the complex
tap gains, respectively.

The terms $M_p\log M_p$ and $N_p\log N_p$ in the complexity of
2D-\gls{3pidft} arise from the one-dimensional transforms required
to apply time-domain windowing along the two estimation dimensions.
 In contrast,
the modified 2D-\gls{am} algorithm operates directly on the \gls{dd}
representation and therefore avoids this transform overhead.
For the parameter settings considered in this work, 2D-\gls{esprit}
has the highest computational complexity among the three methods.
While 2D-\gls{am} and 2D-\gls{3pidft} require $Q$ to be specified in
advance, 2D-\gls{esprit} can infer $Q$.

\section{Simulation Results}
The performance of the proposed methods is evaluated through MATLAB-based simulations. The carrier frequency is set to $3\,\text{GHz}$, and a synthetic channel model. The subcarrier spacing is assumed to be $\Delta f = 15\,\mathrm{kHz}$. The average power of the transmitted signal is assumed to be $\mathbb{E}\left\{|\mathbf{X}[l,k]|^2\right\}=1$, and the \gls{snr} is defined as $\mathrm{SNR} = \frac{1}{\sigma^2}$. The maximum velocity in the environment is set to $500\,\text{km/h}$. The \gls{nmse} of the channel is defined as $\text{NMSE} = \frac{\left\| \mathbf{H}_{r,t} - {\mathbf{\hat{H}}}_{r,t} \right\|_F^2}{\left\|\mathbf{H}_{r,t} \right\|_F^2}$ \cite{aghdaOJVT2026}. We consider $M_{cp} = \lceil l_{\text{max}}\rceil$ and $N_{cp} =\lceil  k_{\text{max}}\rceil$. 
We consider two frame sizes: $(M,N)=32$, corresponding to $(M_p,N_p)=11$, and $(M,N)=64$, corresponding to $(M_p,N_p)=21$. Since the number of receive antennas does not affect the performance, we set $N_r=1$. The number of internal iterations for path cancellation is set to $J=10$, while the window size for \gls{esprit} is set to $(E,F)=(8,8)$. All simulations are averaged over 1000 Monte Carlo runs.

\begin{figure}[!t] 
	\centering 
	\includegraphics[width=\linewidth]{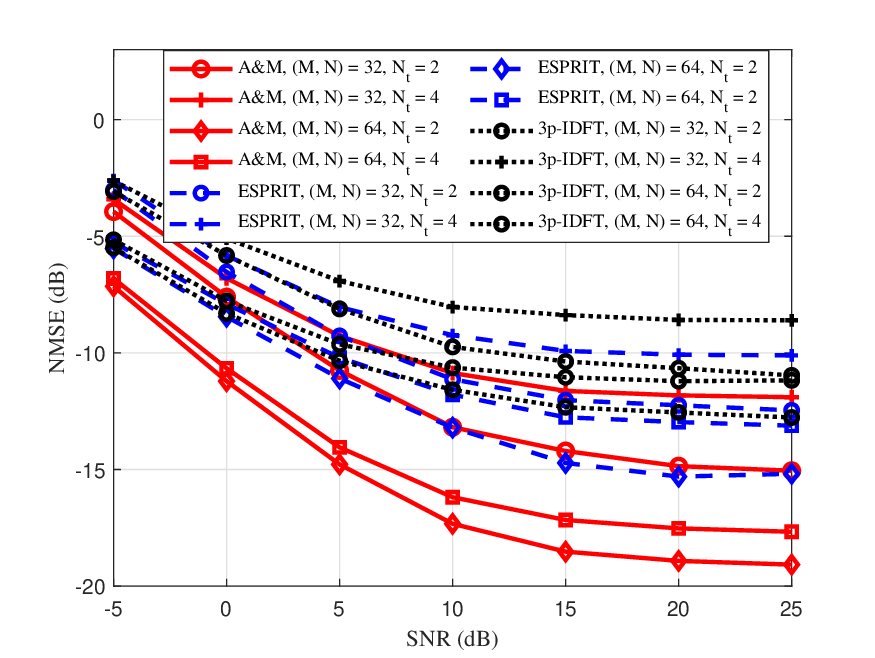} 
	\caption{NMSE  of estimated channel versus SNR.} 
	\label{fig:nmse_snr} 
\end{figure}

\begin{figure}[!t] 
	\centering 
	\includegraphics[width=\linewidth]{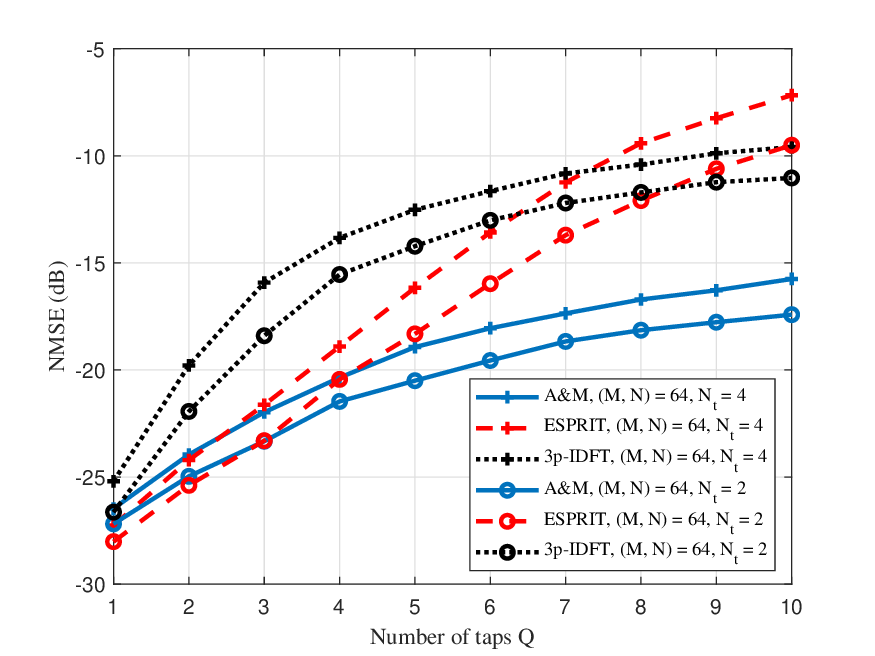} 
	\caption{NMSE  of estimated channel versus number of taps $Q$.} 
	\label{fig:nmse_taps} 
\end{figure}

Fig. \ref{fig:nmse_snr} shows the \gls{nmse} versus \gls{snr} for the different estimation methods. The \gls{am} method consistently outperforms both \gls{3pidft} and \gls{esprit} across all \gls{snr} values, frame lengths, and antenna configurations, while \gls{3pidft} exhibits the worst performance. This may be attributed to the fact that \gls{3pidft} was originally designed for real-valued sinusoidal signals rather than complex tones, potentially limiting its ability to fully exploit the available signal information. The performance of \gls{esprit}, on the other hand, is particularly sensitive to  interference form other antenna or taps, explaining its poor performance under the \gls{eva} channel model, as further investigated in Fig. \ref{fig:nmse_taps}. Increasing the number of transmit antennas degrades the estimation accuracy due to higher inter-antenna interference, resulting in an \gls{nmse} floor even with interference cancellation. In contrast, larger frame lengths improve performance, as they allow larger $(M_p,N_p)$ and consequently higher pilot power.
\begin{figure}[!t] 
	\centering 
	\includegraphics[width=\linewidth]{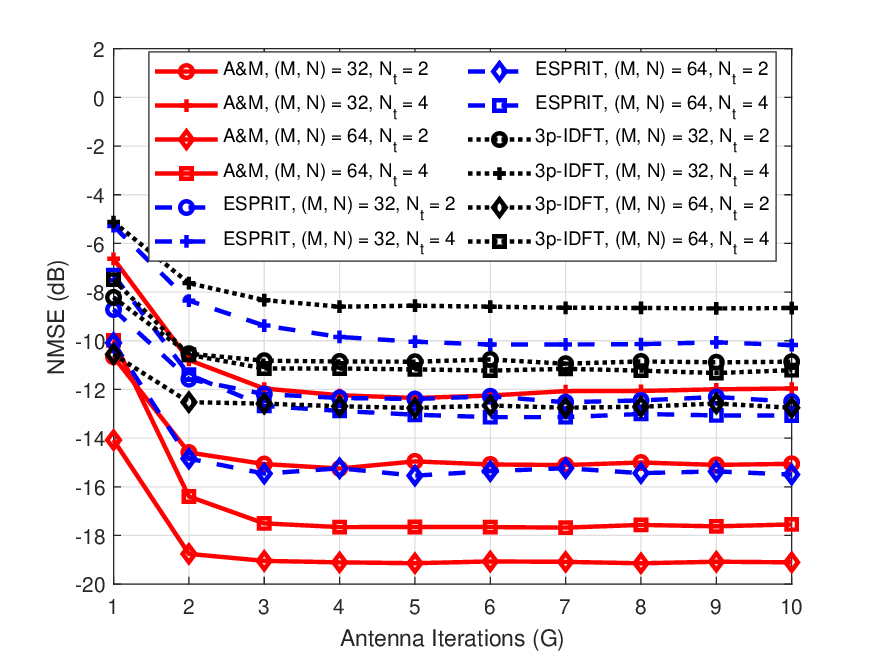} 
	\caption{NMSE  of estimated channel versus number of iterations over antennas.} 
	\label{fig:nmse_iter_antenna} 
\end{figure}

Fig. \ref{fig:nmse_iter_antenna} illustrates the \gls{nmse} of the estimated channel versus the number of antenna iterations, $G$. Increasing $G$ reduces the \gls{nmse} until convergence is reached. As $N_t$ increases, more iterations are required for convergence. For instance, convergence is achieved after only two iterations for $N_t=2$, whereas approximately four iterations are required for $N_t=4$.
Furthermore, the improvement from antenna iterations becomes more significant as $N_t$ increases. For example, with the \gls{am} method and $(M,N)=32$, the \gls{nmse} decreases by approximately 5 dB for $N_t=2$, compared to 8 dB for $N_t=4$. This highlights the importance of antenna iterations in mitigating the increased interference associated with larger numbers of transmit antennas.

Fig. \ref{fig:nmse_taps} shows the \gls{nmse} versus the number of channel taps, $Q$, using a synthetic channel model with $l_{\max}=4$ and $k_{\max}=3$, rather than the \gls{eva} model. Increasing $Q$ generally degrades the estimation accuracy, with \gls{esprit} experiencing a more significant performance loss than \gls{am}. However, \gls{esprit} achieves better performance for smaller $Q$, where interference from other channel taps is lower.
Interestingly, \gls{3pidft} performs better as the number of taps increases. This can be attributed to its time-domain windowing, which is more effective when the channel taps are well separated in delay and Doppler, as is the case for the chosen $l_{\max}$ and $k_{\max}$.

\section{Conclusion}
In this paper, we illustrated the P2CP-based MIMO-OTFS channel-estimation framework in detail and compared three frequency-estimation methods: A\&M, \gls{3pidft} interpolation, and ESPRIT. The simulation results showed that A\&M provides the best overall trade-off between channel-estimation accuracy and computational complexity under the considered multipath and MIMO scenarios. ESPRIT can be competitive when the channel contains fewer paths and less interference, whereas its performance degrades more significantly in dense multipath conditions. Overall, the results indicate that A\&M is a suitable frequency-estimation method for the P2CP framework.

\bibliography{references}
\bibliographystyle{IEEEtran}

\vfill

\end{document}